\documentclass[twocolumn]{aastex701}
\usepackage[horizontal=false,skipempty=true]{credits}

\newcommand{\Gaia}{\textit{Gaia}}
\newcommand{\TESS}{\textit{TESS}}

\usepackage{lipsum}
\usepackage{natbib}

\begin{document}

\title{A Self-lensing White Dwarf in a Gaia Astrometric Binary}

\author[0000-0003-2431-981X]{D. M. Rowan}\thanks{NHFP Hubble Fellow}
\email{dmrowan@berkeley.edu}
\affiliation{Department of Astronomy, University of California, Berkeley, CA 94720, USA}

\begin{abstract}

Self-lensing binaries are edge-on systems where a compact object gravitationally magnifies its luminous companion at conjunction. Five systems were detected using \textit{Kepler} photometry. Starting from edge-on \textit{Gaia} astrometric orbits, we search for repeated brightenings at conjunction in \textit{TESS} photometry. We identify and characterize one self-lensing binary, TIC~272090787, a G dwarf at a distance of 124~pc. We jointly fit the \Gaia{} epoch astrometry and radial velocities and find a circular, edge-on orbit (period $P = 79.587 \pm 0.010$~d, eccentricity $e < 0.023$, inclination $i = 89.98 \pm 0.40^\circ$) where the companion contributes $< 1\%$ of the $G$-band light. A fit to the pulses with a self-lensing model gives a white dwarf mass of $0.60$--$0.67~M_\odot$, in good agreement with the dynamical mass. Finally, we use the depth of the eclipse when the white dwarf passes behind the star to constrain its effective temperature to $7700$--$8500$~K, which is consistent with the limits from the GALEX ultraviolet photometry. 
\end{abstract}

%% PASP uses Unified Astronomy Thesaurus (UAT) concepts:
\keywords{\uat{White dwarf stars}{1799} --- \uat{Astrometric binary stars}{79} --- \uat{Eclipsing binary stars}{444}}


\section{Introduction} \label{sec:intro}

Self-lensing binaries are a rare subset of eclipsing binaries where a compact object acts as a gravitational lens, magnifying its companion star at conjunction \citep{Gould95, Agol02, Sahu03, Farmer03, Rahvar11}. While these signals have only been detected for five \textit{Kepler} star+white dwarf (WD) binaries \citep{Kruse14, Kawahara18, Masuda19b}, the method can in principle be used to detect dormant star+black hole and star+neutron star binaries \citep{Masuda19, Wiktorowicz21, Chawla24}, though such systems are expected to be far rarer.

Close star+compact object binaries can also be characterized using ellipsoidal variability, relativistic beaming, or reflection effects \citep[e.g.,][]{Faigler12, Rowan21, Gomel23}, but only at short periods ($\lesssim 10$~days) for main-sequence (MS) stars. Unlike these photometric signals, the amplitude of the self-lensing signal increases with orbital period, as $P^{2/3}$, but it does require that the orbit be edge-on. 

There are five known self-lensing binaries, all of which are WD+MS binaries. KOI-3278 is a G dwarf with a $0.5$--$0.6~M_\odot$ WD in an 88~d orbit \citep{Kruse14, Yahalomi19}. The four others have orbital periods between one and two years \citep{Kawahara18, Masuda19b, Masuda20}. One of them, KIC~8145411, was originally reported to host a $0.2~M_\odot$ WD in an orbit too wide for binary evolution to produce \citep{Masuda19b}, but was later shown to instead be a triple \citep{Yamaguchi24c}.

The dormant star+WD binaries detectable through self-lensing are typically on au-scale orbits, making them important probes of binary evolution and mass transfer. These orbits are too close for the WD progenitor to have evolved without interacting, and wider than standard common envelope evolution predicts \citep{Kawahara18, Yamaguchi24a, Yamaguchi24b}. \Gaia{} DR3 astrometry revealed more than 3000 candidate WD+MS binaries with periods of 100--1000~d \citep{Shahaf23, Shahaf24, Hallakoun24}, and population models do not yet reproduce their numbers or their mass distributions \citep{Yamaguchi25}. The self-lensing and astrometric samples have not been reconciled. From the five \textit{Kepler} binaries, \citet{Yamaguchi24d} estimate that $(1.1 \pm 0.6)\%$ of solar-type stars have a WD companion at these periods, a space density 20--100 times that of the astrometrically identified WD+MS binaries.

The Transiting Exoplanet Survey Satellite \citep[\TESS{};][]{Ricker15} observes far more bright stars than \textit{Kepler} did, extending the number of stars for which self-lensing signals could be identified  \citep{Masuda19, Wiktorowicz21, Sajadian24, Yamaguchi24d}. However, \TESS{} observes most stars for only $\sim$27~d at a time, so a typical self-lensing binary shows a single pulse in a sector. It is also challenging to distinguish between a $\sim$1~ppt pulse that comes from self-lensing and signals from instrumental systematics and intrinsic stellar variability. \citet{Sorabella24} recovered two pulses of the \textit{Kepler} binary KIC~12254688 in \TESS{} data, and \citet{Yamaguchi24d} searched for non-repeating pulses and presented preliminary candidates, but no new self-lensing binary has yet been confirmed with \TESS{}.

By combining \TESS{} data with external constraints on potential star+WD binary orbits, the search volume can be reduced considerably. An astrometric orbit directly measures the orbital inclination, so edge-on binaries can be selected. The astrometric orbit also predicts the times of conjunction, narrowing the time windows where self-lensing signals can be searched for. 

Here we search for self-lensing WD+MS binaries using the astrometric orbits of \Gaia{} DR4 \citep{GaiaCollaboration26, Arenou26}. We select edge-on orbits, search the \TESS{} light curves for brightenings at the predicted conjunctions, and identify one candidate, TIC~272090787, a G dwarf with a $0.636 \pm 0.023~M_\odot$ companion in a 79.6~d orbit. 

We describe the target selection strategy and pulse identification in \S\ref{sec:target_selection}. Section~\ref{sec:orbit} presents the joint fit to the \Gaia{} epoch astrometry and radial velocities, and \S\ref{sec:sed} the spectral energy distribution of the binary. In \S\ref{sec:lightcurve} we characterize the pulses and compare them with a lens model, and we summarize in \S\ref{sec:conclusions}.

\section{Target Selection} \label{sec:target_selection}

\begin{figure}
    \centering
    \includegraphics[width=\linewidth]{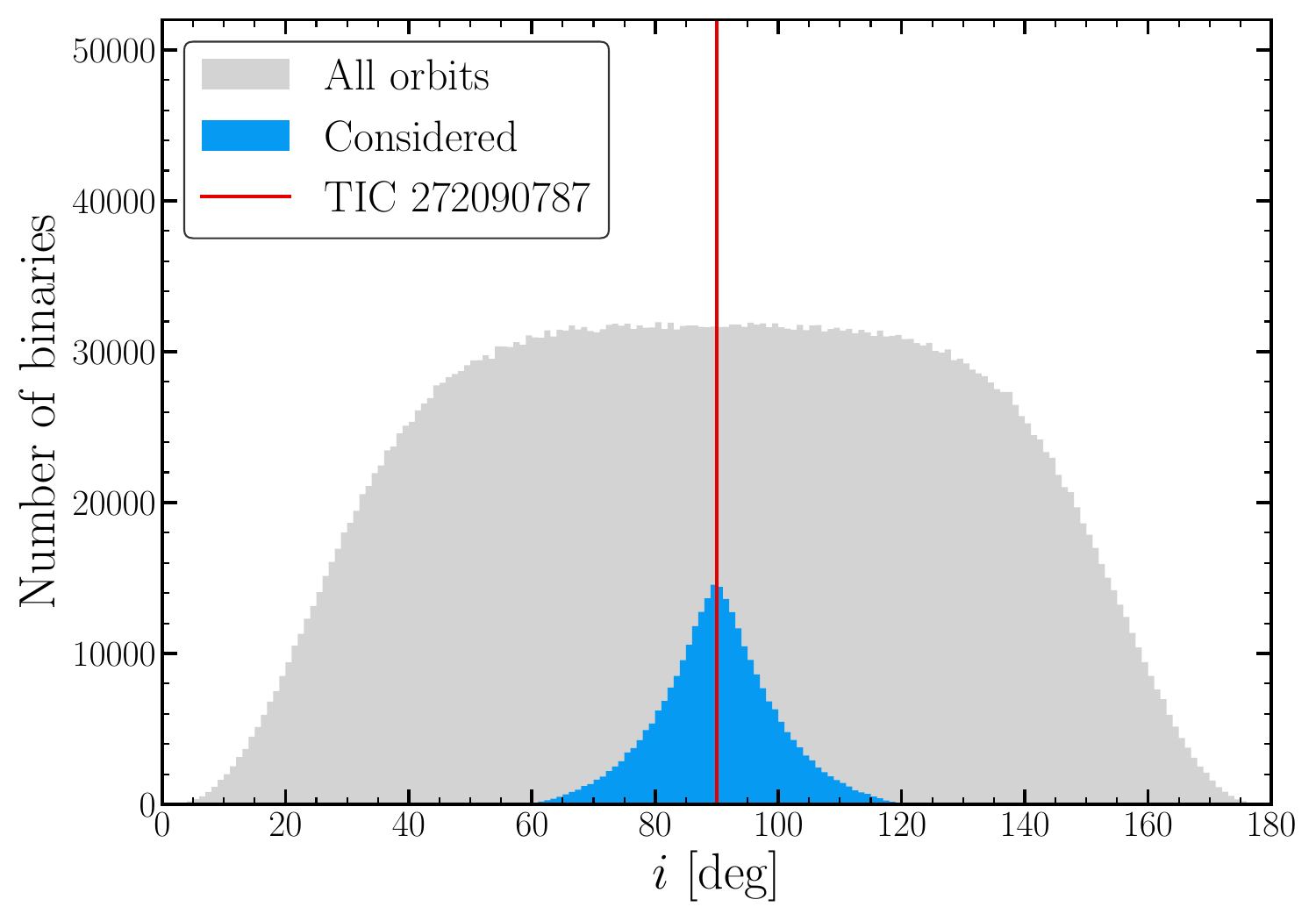}
    \caption{Inclinations of the \Gaia{} DR4 astrometric orbits (gray) and of the orbits we consider (blue), which are consistent with edge-on at $2\sigma$ and have $G < 14.5$~mag. The red line marks TIC~272090787.}
    \label{fig:inclination}
\end{figure}

We start from the 3,874,690 astrometric orbits in the reprocessed \Gaia{} DR4 astrometric orbit catalog (El-Badry, in preparation). A compact companion only lenses its primary if the orbit is close to edge-on, so we keep orbits whose inclination is consistent with $90^\circ$ at $2\sigma$, $|\cos i| < 2\sigma_{\cos i}$. Since the catalog does not include the covariance matrix on the Thiele-Innes elements, we estimate the inclination uncertainty as $\sigma_{\cos i} = 1.25\,\sigma_{a_0}/a_0$. In order to select targets bright enough for \TESS{} photometry, we also require $G < 14.5$~mag. This leaves $\sim 280{,}000$ targets, which we show in Figure \ref{fig:inclination}.

If a binary is self-lensing, we can expect to observe pulses at conjunction. The astrometric orbit gives a reference conjunction time $T_c$. The $N$th conjunction occurs at 
\begin{equation}
    t_N = T_c + N P,
    \label{eq:tconj}
\end{equation}
\noindent where $P$ is the orbital period, with an uncertainty on $t_N$
\begin{equation}
    \sigma_{t_N}^2 = \sigma_{T_c}^2 + N^2 \sigma_P^2.
    \label{eq:sigma_tconj}
\end{equation}
\noindent While we can use $\sigma_P$ directly from the astrometric catalog, we approximate $\sigma_{T_c}$ since the catalog does not include the covariance matrix on the fit parameters. For a circular, edge-on orbit the photocenter moves along a line on the sky, $x(t) = a_0 \sin[2\pi(t - T_c)/P]$, and near conjunction $x \approx (2\pi a_0/P)(t - T_c)$. An uncertainty in the position $\sigma_x$ at conjunction then corresponds to an uncertainty in the conjunction time $\sigma_{T_c} = (P/2\pi)\,\sigma_x/a_0$. Assuming that the astrometric measurements are evenly spread through orbital phase, the uncertainty in the position at conjunction is the same as the uncertainty in the position at quadrature, so $\sigma_x \approx \sigma_{a_0}$ and
\begin{equation}
    \sigma_{T_c} \approx \frac{P}{2\pi}\,\frac{\sigma_{a_0}}{a_0}.
    \label{eq:sigma_tc}
\end{equation}

\begin{figure}
    \centering
    \includegraphics[width=\linewidth]{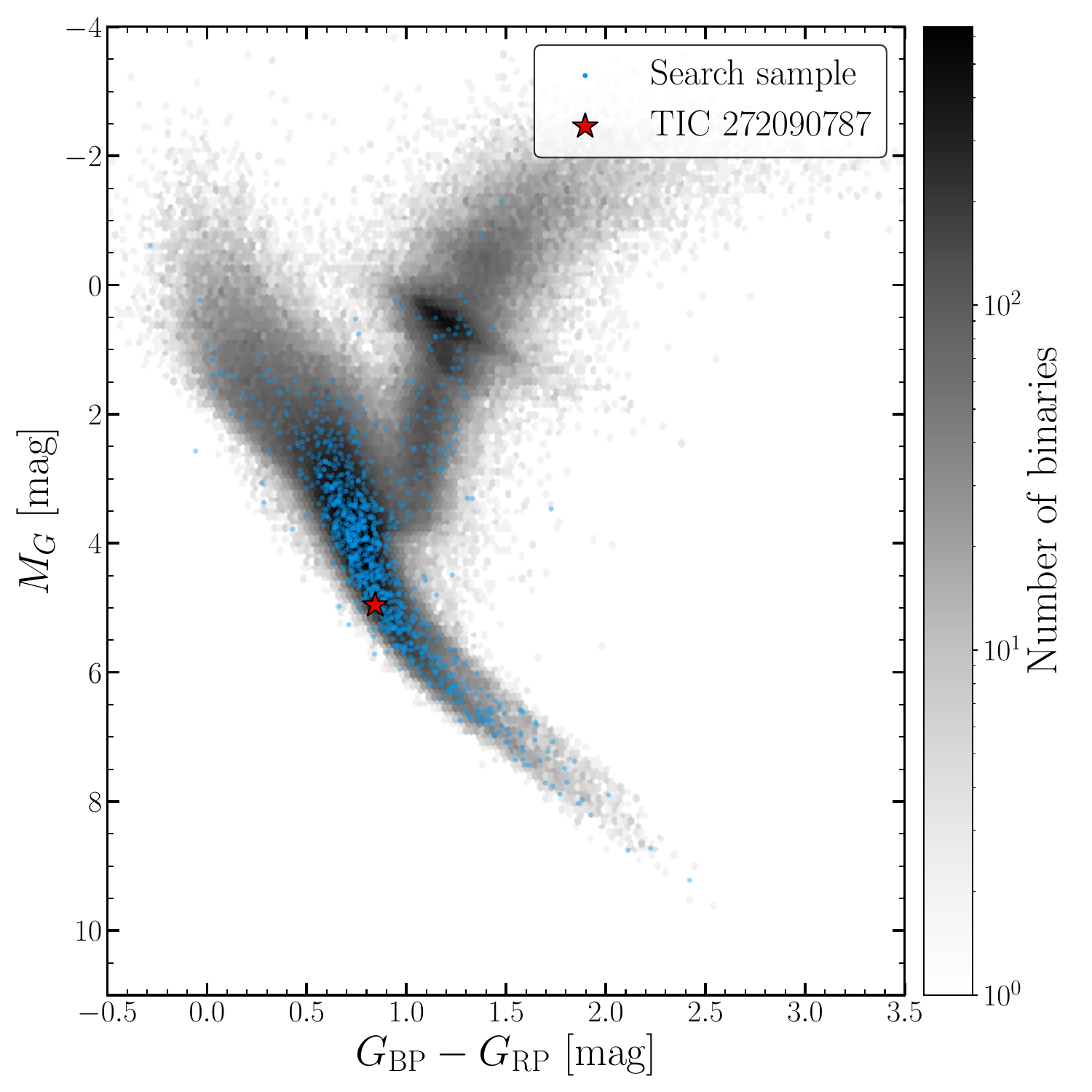}
    \caption{Extinction-corrected color--magnitude diagram of the edge-on binaries with $G < 14.5$~mag (gray density), the 1,085 binaries of the search sample (blue), and TIC~272090787 (red star).}
    \label{fig:cmd}
\end{figure}

Because each predicted conjunction time is uncertain, we count a sector only if one of the conjunctions falls within the \TESS{} observing dates with at least 90\% probability, for a Gaussian of width $\sigma_{t_N}$ centered on $t_N$. We use {\tt tess-point} \citep{Burke20} to determine when \TESS{} observed each star. This cut removes conjunctions near the edges of the data and binaries that have large $\sigma_{t_N}$ where we cannot confidently localize potential pulses. In order to reduce false positives from intrinsic stellar variability and systematics like asteroid crossing events, we require at least ten such sectors among \TESS{} sectors 1--105. After making this cut, we are left with 1,085 binaries. Figure \ref{fig:cmd} shows these targets on the \Gaia{} color--magnitude diagram, corrected for extinction \citep{Bovy16, Green19, Drimmel03, Marshall06}.

We then search the \TESS{} light curves of these 1{,}085 binaries for self-lensing signals. We use the TESS-SPOC full-frame image light curves \citep{Caldwell20} as the default pipeline when available, and use the Quick-Look Pipeline (QLP) light curves \citep{Huang20a, Huang20b, Kunimoto21, Kunimoto22} otherwise, keeping only cadences with no quality flags. We use the PDCSAP flux for TESS-SPOC and the raw aperture flux for QLP, and we apply no detrending. Light curves exist for 997 of the 1,085 binaries, with a median of 13 sectors each. 

If a binary is self-lensing, we expect to see a brightening with duration matching the transit time, typically a few hours. We quantify the amount of brightening by comparing the flux in an interval of width $w$ to that of adjacent intervals. The excess flux is 
\begin{equation} \label{eq:excess_flux}
    \Delta F = \bar{F}_{\rm in} - \frac{1}{2}\left(\bar{F}_{\rm before} + \bar{F}_{\rm after}\right),
\end{equation}
\noindent where $\bar{F}_{\rm in}$ is the mean flux in the window, and $\bar{F}_{\rm before}$ and $\bar{F}_{\rm after}$ are the mean fluxes in the two adjacent windows of the same width immediately before and after it. A self-lensing signal at conjunction gives $\Delta F > 0$, whereas an eclipse gives $\Delta F < 0$. We use a window only if at least half of its cadences have data, so $\Delta F$ is not measured within one and a half windows of a gap or of the edge of a sector.

\begin{figure}
    \centering
    \includegraphics[width=\linewidth]{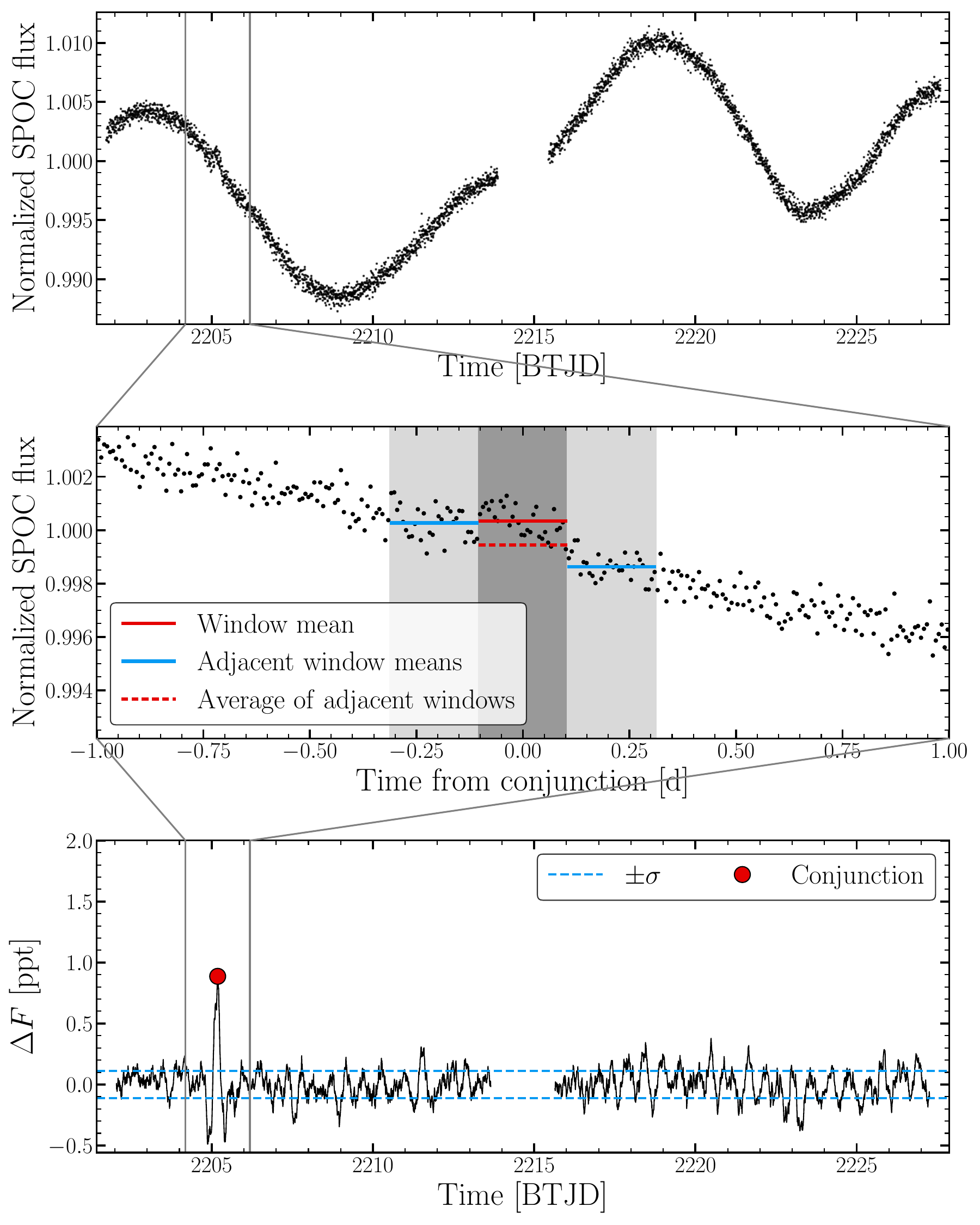}
    \caption{Example of the excess flux $\Delta F$ calculated for one sector of TIC~272090787. The top panel shows the full light curve of sector 33. The middle panel shows a two-day window around the predicted conjunction. The dark gray band shows the window around the conjunction and the light gray bands show the adjacent windows, used to set the baseline (Equation \ref{eq:excess_flux}). The bottom panel shows $\Delta F$ over the full sector light curve, where the only significant peak is at the predicted conjunction time, marked in red.}
    \label{fig:contrast}
\end{figure}

To set the per-sector noise level, we calculate $\Delta F$ with the window centered on every cadence of a sector and take $\sigma$ to be the robust standard deviation of these values. The ratio $\Delta F/\sigma$ is the significance of the brightening event relative to the variability of that sector. Figure~\ref{fig:contrast} shows an example of this detection procedure for one conjunction of TIC~272090787.

Real self-lensing signals can be distinguished from intrinsic stellar variability and spacecraft systematics since they repeat with the orbital period. We calculate $\Delta F_k/\sigma_k$ for every conjunction $k$ and write the detection statistic 
\begin{equation}
    S = \sqrt{N_{\rm conj}}\ \mathrm{median}\left(\frac{\Delta F_k}{\sigma_k}\right).
\end{equation}
\noindent We expect real self-lensing signals to have large $S$ where there is a self-lensing pulse at every conjunction. 

Since this statistic depends on the adopted ephemeris and the window used to calculate $\Delta F_k/\sigma_k$, we step over a three-dimensional grid in reference conjunction time ($\Delta T_c$), period ($\Delta P$), and window ($w$). We use a range of $\pm3\sigma_{T_c}$ for $\Delta T_c$ and $\pm3\sigma_P$ for $\Delta P$. We step over nine values of $w$ ranging from 2 to 12~hr. A star of solar density is crossed centrally in $13\,{\rm hr}\,(P/1\,{\rm yr})^{1/3}$, which is 2~hr at the shortest period in the sample (1.2~d) and 11~hr at the longest (243~d), and this sets the range of widths. 

We search both the superior and inferior conjunctions, since astrometry does not tell us for which one the photometric primary is behind. We use the largest $|S|$ over the grid of ($\Delta T_c$, $\Delta P$, $w$), where $S > 0$ corresponds to brightening and $S < 0$ corresponds to dimming. 

\begin{figure}
    \centering
    \includegraphics[width=\linewidth]{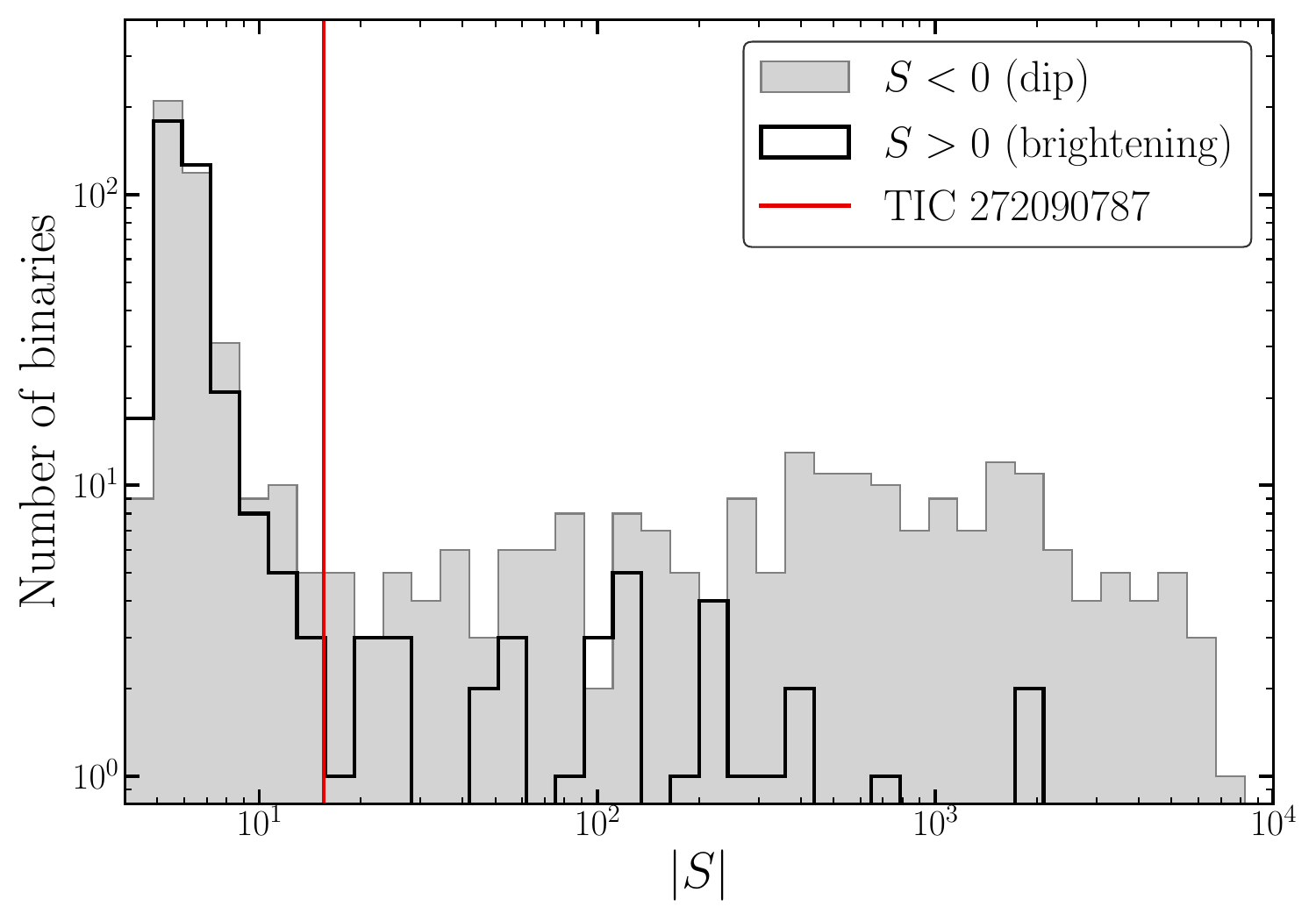}
    \caption{Distribution of the search statistic $|S|$ for the 994 binaries searched, shown separately for binaries whose largest $|S|$ is a dip ($S < 0$, gray) and a brightening ($S > 0$, black). Binaries with no signal at conjunction pile up at $|S| \simeq 5$--7, and the long tail of dips is eclipsing binaries. The red line marks TIC~272090787.}
    \label{fig:search}
\end{figure}

Figure~\ref{fig:search} shows the distribution of $S$ for the 994 binaries with at least three conjunctions. Most have $|S| \simeq 5$--7, which is set by the noise of the \TESS{} light curves. There are 226 binaries with $S < -10$ that are eclipsing, but we find most of the false positives at $S > 10$ are also eclipsing binaries where the grid search identifies a window centered on the eclipse ingress or egress. Eclipses produce the largest positive values of $S$ only when the eclipse itself lies outside the range of trial ephemerides. We inspect the light curves of the 50 binaries with the largest positive $S$ (down to $S = 8.6$).

Of these, 33 are eclipsing binaries where the brightening is flagged during ingress or egress. Fifteen show instrumental effects or intrinsic stellar variability. TIC~272090787 (\Gaia{} DR4 5213080743808714112) has $S = 15.5$ with the 5~hr window and ranks 34th of the 994; the 33 binaries above it are 30 eclipsing binaries and three with systematics. It shows a brightening of $\sim$0.9~ppt in the nine conjunctions measured at its best trial ephemeris, which is $1.0\sigma$ from the astrometric prediction in $T_c$ and $2.5\sigma$ in period. Its $S$ is largest for the 4 and 5~hr windows (15.0 and 15.5) and falls for both narrower and wider ones. Another, \Gaia{} DR4 4763604543604790272, has a 21.7~d period and a 0.2~ppt excess summed over 40 conjunctions, but its individual conjunctions do not show a convincing brightening, and we do not consider it further here. 

Contemporaneously with our selection of these self-lensing binary candidates, both were reported in \citet{Kawahara26}, though we only characterize TIC~272090787 here. We discuss the differences in our approach and results in \S\ref{sec:conclusions}.

\section{Orbit Modeling} \label{sec:orbit}

\begin{deluxetable*}{lccc}
\tablecaption{Orbital parameters of TIC~272090787 from the joint fit to the \Gaia{} DR4 epoch astrometry and radial velocities, and from fits to the astrometry alone and to the radial velocities alone. Values are posterior medians with 16th and 84th percentile uncertainties. \label{tab:orbit}}
\tablehead{\colhead{Parameter} & \colhead{Joint} & \colhead{Astrometry only} & \colhead{RVs only}}
\startdata
$P$ [d] & $79.587 \pm 0.010$ & $79.570 \pm 0.012$ & $79.617^{+0.017}_{-0.016}$ \\
$e$ & $0.009^{+0.008}_{-0.006}$ & $0.013^{+0.011}_{-0.008}$ & $0.008^{+0.008}_{-0.006}$ \\
$\omega$ [deg] & $29^{+34}_{-35}$ & $73^{+60}_{-44}$ & $-11^{+86}_{-90}$ \\
$\Omega$ [deg] & $174.10 \pm 0.37$ & $174.07 \pm 0.37$ & \nodata \\
$i$ [deg] & $89.98^{+0.40}_{-0.39}$ & $89.96 \pm 0.39$ & \nodata \\
$a_0$ [mas] & $1.3099 \pm 0.0084$ & $1.3077^{+0.0087}_{-0.0085}$ & \nodata \\
$K_1$ [$\rm{km\,s^{-1}}$] & $22.10 \pm 0.21$ & \nodata & $22.05^{+0.23}_{-0.22}$ \\
$\gamma$ [$\rm{km\,s^{-1}}$] & $49.69 \pm 0.14$ & \nodata & $49.71 \pm 0.15$ \\
$s_1$ [$\rm{km\,s^{-1}}$] & $0.28^{+0.23}_{-0.19}$ & \nodata & $0.25^{+0.23}_{-0.18}$ \\
$\varpi$ [mas] & $8.0832 \pm 0.0065$ & $8.0815^{+0.0068}_{-0.0066}$ & \nodata \\
$\mu_{\alpha^*}$ [$\rm{mas\,yr^{-1}}$] & $1.5525 \pm 0.0044$ & $1.5521 \pm 0.0043$ & \nodata \\
$\mu_\delta$ [$\rm{mas\,yr^{-1}}$] & $31.5739 \pm 0.0042$ & $31.5728^{+0.0043}_{-0.0041}$ & \nodata \\
$f(M)$ [$M_\odot$] & $0.0890 \pm 0.0025$ & $0.0893^{+0.0018}_{-0.0017}$\tablenotemark{a} & $0.0884^{+0.0028}_{-0.0026}$ \\
\enddata
\tablenotetext{a}{Astrometric mass function, $(a_0/\varpi)^3/P^2$, with $a_0/\varpi$ in au and $P$ in yr. The other two columns give the spectroscopic mass function from $K_1$.}
\end{deluxetable*}

\begin{figure*}[t!]
    \centering
    \includegraphics[width=\linewidth]{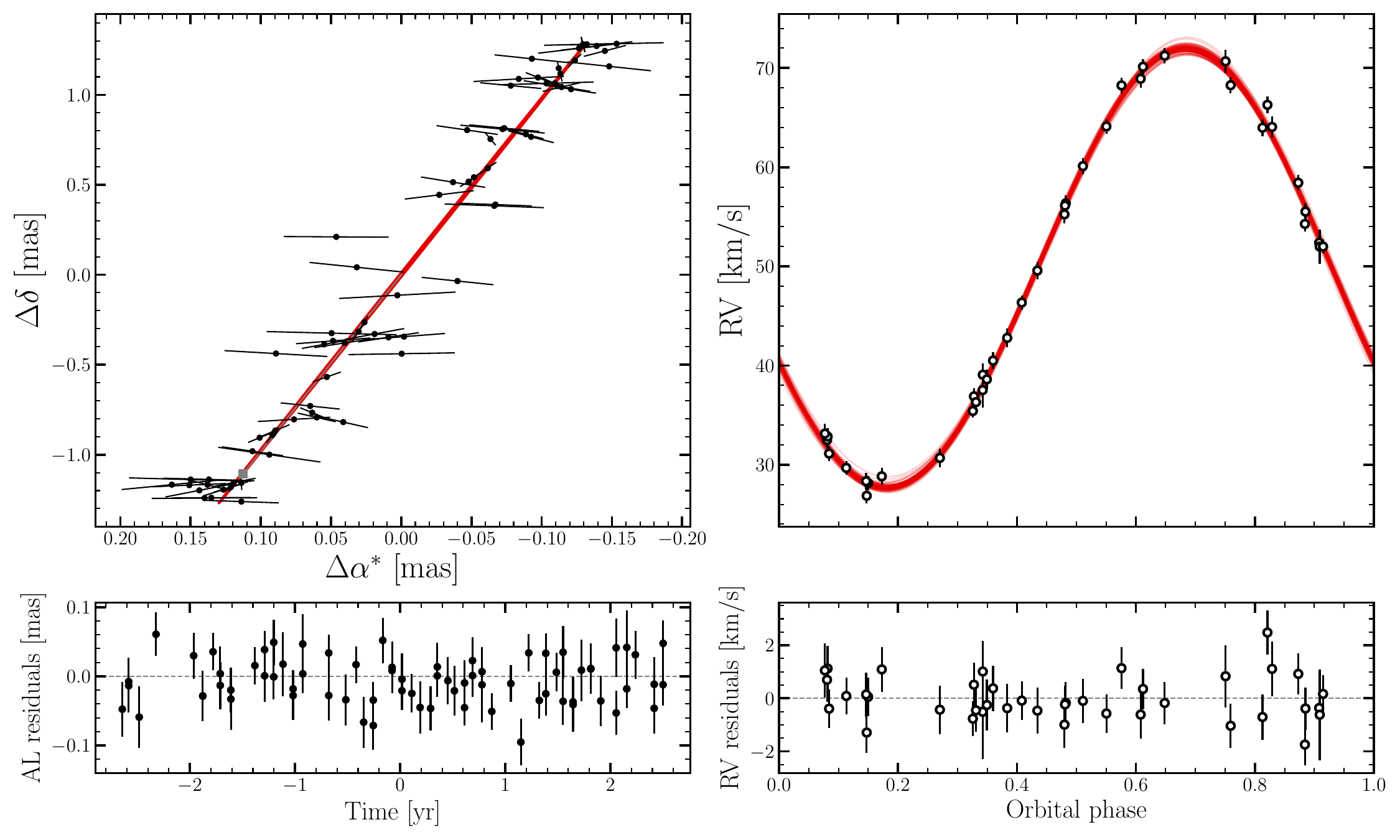}
    \caption{Joint orbit solution for TIC~272090787. Top left: the orbit of the photocenter on the sky (red). Each point is one \Gaia{} transit, placed at the position the model predicts for that time and displaced by its along-scan residual, and the line through it shows the along-scan uncertainty. The gray square marks periastron. Top right: the RVS radial velocities folded on the orbital period, with the models of 100 posterior samples (red). Phase zero is the \Gaia{} DR4 reference epoch, JD~2457936.875. Bottom: the along-scan residuals as a function of time and the radial velocity residuals as a function of phase. The velocity error bars include the median jitter.}
    \label{fig:orbit}
\end{figure*}

We jointly model the epoch astrometry and radial velocities (RVs) from \Gaia{} DR4 to characterize the nature of the companion to TIC~272090787. The \Gaia{} non-single-star catalog reports independent astrometric and spectroscopic solutions for this binary, but not a joint solution. We model the along-scan position at time $t$, measured from the DR4 reference epoch, as
\begin{equation}
    \eta(t) = \left(\Delta\alpha^* + \mu_{\alpha^*} t\right)\sin\psi + \left(\Delta\delta + \mu_\delta t\right)\cos\psi + \varpi\,\Pi_\eta + \eta_{\rm{orb}},
\end{equation}
where $\psi$ is the scan angle, $\Pi_\eta$ is the along-scan parallax factor, $\Delta\alpha^*$ and $\Delta\delta$ are position offsets, $\mu_{\alpha^*}$ and $\mu_\delta$ are the proper motions, and $\varpi$ is the parallax. The binary orbit enters as $\eta_{\rm{orb}}$,
\begin{equation}
    \eta_{\rm{orb}} = \left(BX + GY\right)\sin\psi + \left(AX + FY\right)\cos\psi,
\end{equation}
written with the Thiele-Innes constants $A$, $B$, $F$, and $G$ and the coordinates in the orbital plane, $X = \cos E - e$ and $Y = \sqrt{1-e^2}\sin E$, where $E$ is the eccentric anomaly. The radial velocity of the primary is
\begin{equation}
    v(t) = \gamma + K_1\left[\cos\left(\nu + \omega\right) + e\cos\omega\right],
\end{equation}
where $\nu$ is the true anomaly. The astrometry and the velocities share the period $P$, the eccentricity $e$, and the phase of periastron.

The astrometry and the radial velocities contribute to the likelihood as
\begin{equation}
    \ln\mathcal{L} = \ln\mathcal{L}_{\rm ast} + \ln\mathcal{L}_{\rm RV},
\end{equation}
\noindent where the likelihood for the astrometry is 
\begin{equation}
    \ln\mathcal{L}_{\rm ast} = -\frac{1}{2}\sum_{j} \frac{\left[\eta_j - \eta(t_j)\right]^2}{\sigma_{\eta_j}^2},
\end{equation}
\noindent and the likelihood for the radial velocities is
\begin{equation}
    \ln\mathcal{L}_{\rm RV} = -\frac{1}{2}\sum_{k} \left[\frac{\left[v_k - v(t_k)\right]^2}{\sigma_k^2 + s_1^2} + \ln\left(\sigma_k^2 + s_1^2\right)\right].
\end{equation}
Here $\eta_j$ is the along-scan position measured at the $j$th of the 73 \Gaia{} transits, at time $t_j$, with formal uncertainty $\sigma_{\eta_j}$, and $v_k$ is the $k$th of the 40 RVS velocities, at time $t_k$, with uncertainty $\sigma_k$. The model $\eta(t_j)$ uses the scan angle and parallax factor of transit $j$. The velocity jitter $s_1$ is a free parameter.

The prior on the jitter is uniform in $s_1$ below the median velocity uncertainty, falls as $1/s_1$ above it, and ends at $5~\rm{km\,s^{-1}}$. All other priors are uniform. We use Markov Chain Monte Carlo (MCMC) with {\tt emcee} \citep{ForemanMackey13} to sample the posterior. We use 64 walkers and run the chains for 100{,}000 iterations, discarding the first 20{,}000 iterations as burn-in.

\begin{figure*}[t!]
    \centering
    \includegraphics[width=\linewidth]{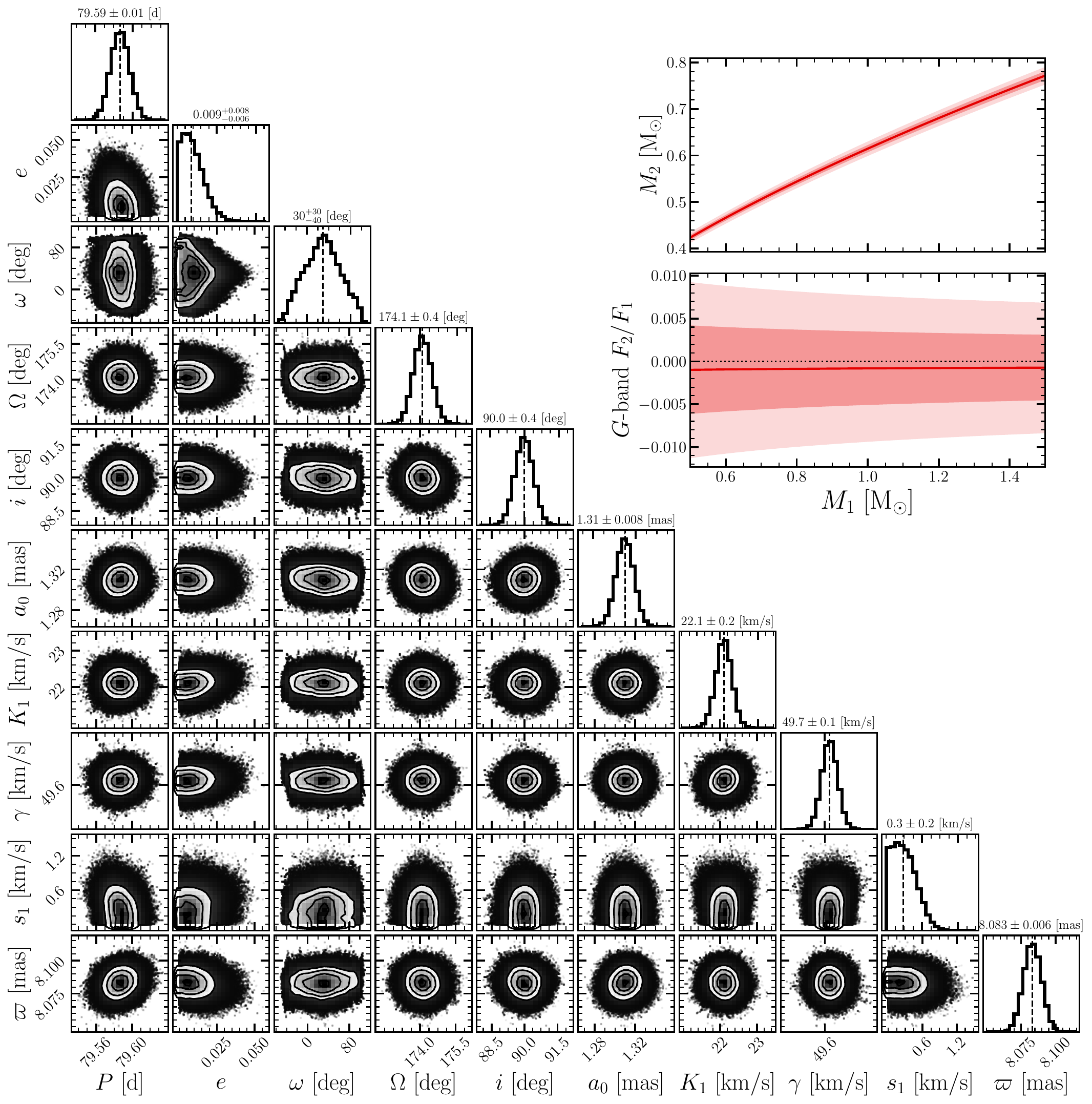}
    \caption{Posteriors of the orbital parameters from the joint fit. The dashed lines mark the medians. Top right: the companion mass $M_2$ implied by the mass function and the inclination (upper panel) and the $G$-band flux ratio of the companion implied by the joint fit (lower panel), as functions of the assumed primary mass $M_1$. The lines are the medians and the bands contain 68\% and 95\% of the samples.}
    \label{fig:orbit_corner}
\end{figure*}

Figure~\ref{fig:orbit} shows the astrometric orbit and the radial velocities with the joint solution. Table~\ref{tab:orbit} reports the median and $1\sigma$ uncertainties from the posteriors. Figure~\ref{fig:orbit_corner} shows the posteriors. The period is $P = 79.587 \pm 0.010$~d and the velocity semi-amplitude is $K_1 = 22.10 \pm 0.21~\rm{km\,s^{-1}}$, consistent with the values reported in the \Gaia{} NSS catalog. The orbit is consistent with circular, with $e < 0.023$ at 95\% confidence, so $\omega$ is poorly constrained. The inclination is $i = 89.98 \pm 0.40^{\circ}$, consistent with an exactly edge-on orbit.

The semi-major axis of the photocenter is $a_0 = 1.3099 \pm 0.0084$~mas, which is $0.1620 \pm 0.0010$~au at the distance of $123.7 \pm 0.1$~pc. The spectroscopic mass function is $f(M) = 0.0890 \pm 0.0025~M_\odot$.

The astrometry measures the orbit of the photocenter, with semi-major axis $a_0$, and the velocities measure the orbit of the primary, with semi-major axis $a_1$, which follows from $K_1$, $P$, $e$, and $i$. Comparing the two constrains the light of the companion. For a mass ratio $q = M_2/M_1$ and a $G$-band flux ratio $\epsilon = F_2/F_1$, the semi-major axes of the primary and the photocenter are
\begin{equation}
    a_1 = a\,\frac{q}{1+q}, \qquad a_0 = a\left(\frac{q}{1+q} - \frac{\epsilon}{1+\epsilon}\right),
\end{equation}
where $a$ is the semi-major axis of the relative orbit. A dark companion gives $a_0 = a_1$, and a companion that contributes light pulls the photocenter toward the center of mass, so that $a_0 < a_1$. We measure $a_1/a_0 = 0.998 \pm 0.011$. Solving for the flux ratio gives $\epsilon = q\left(a_1/a_0 - 1\right)/\left(a_1/a_0 + q\right)$, where $q$ follows from the mass function, the inclination, and an assumed primary mass. For the primary mass of Section~\ref{sec:sed}, $M_1 = 1.06~M_\odot$, we find $\epsilon = (-0.1 \pm 0.4)\%$, and $\epsilon < 0.8\%$ at 97.5\% confidence. The limit depends only weakly on the primary mass, ranging from 0.9\% for $M_1 = 0.5~M_\odot$ to 0.7\% for $M_1 = 1.5~M_\odot$ (Figure~\ref{fig:orbit_corner}). The companion therefore contributes less than 1\% of the light in the $G$ band. 

Figure \ref{fig:orbit_corner} also shows the companion mass as a function of $M_1$, from the mass function and the inclination. It rises from $M_2 = 0.42~M_\odot$ for $M_1 = 0.5~M_\odot$ to $0.77~M_\odot$ for $M_1 = 1.5~M_\odot$, and for a given $M_1$ its uncertainty is below $0.01~M_\odot$. For any realistic range of $M_1$ given the color--magnitude diagram position (Figure \ref{fig:cmd}), the companion is $\sim 0.6~M_\odot$, suggesting it is most likely a white dwarf. 

\section{Spectral Energy Distribution} \label{sec:sed}

\begin{figure*}[t!]
    \centering
    \includegraphics[width=\linewidth]{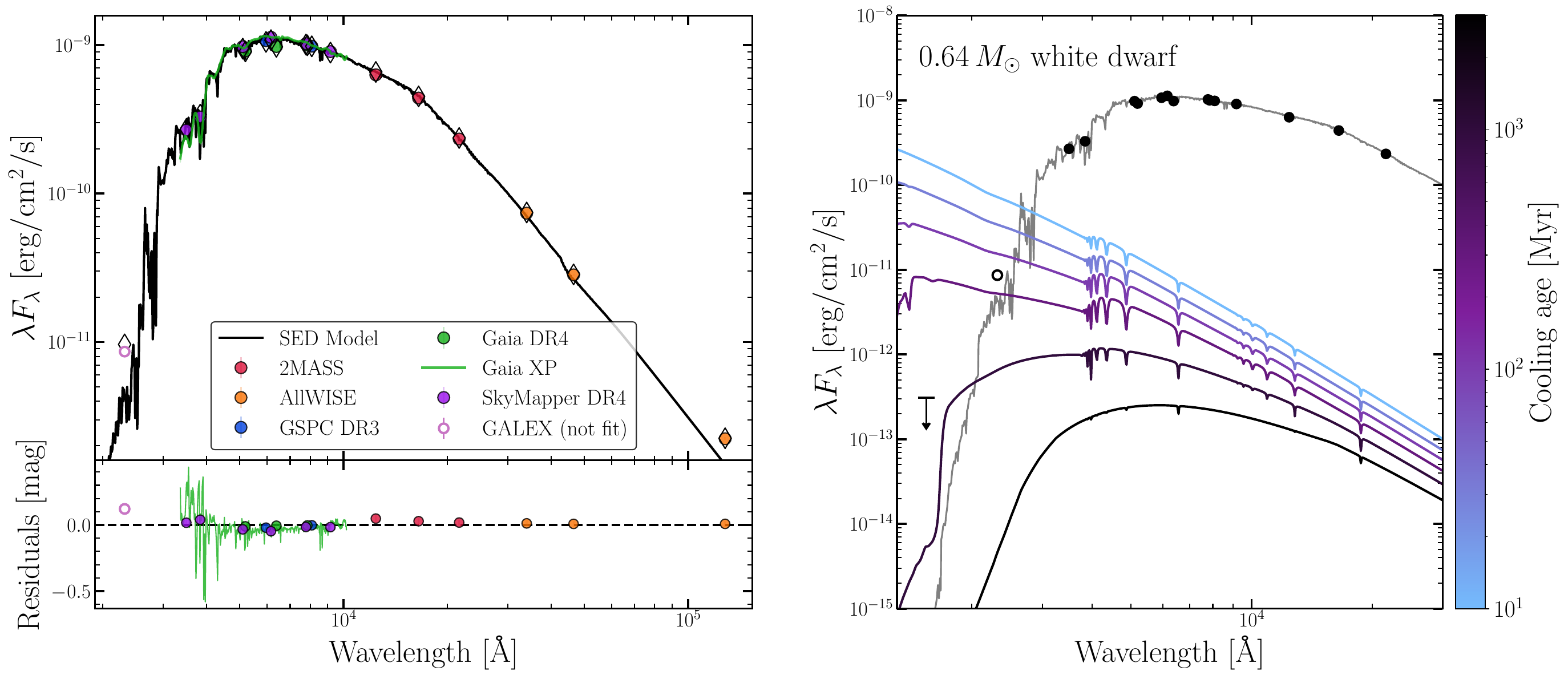}
    \caption{Spectral energy distribution of TIC~272090787. Left: the photometry, the \Gaia{} DR4 XP spectrum, and the single-star model at the median of the posterior (top), and the residuals (bottom). The GALEX NUV magnitude (open circle) and the XP spectrum are not used in the fit. The open diamonds are the model magnitudes in each band. Right: the same photometry (black), with the NUV magnitude as an open circle and the assumed FUV upper limit as an arrow, compared with the SED model of the primary (gray) and models of a $0.64~M_\odot$ hydrogen-atmosphere WD at cooling ages from 10~Myr to 3~Gyr. The WD effective temperature, surface gravity, and luminosity at each age are from the Montreal cooling models \citep{Bedard20} in \texttt{WDPhotTools} \citep{Lam22}, and the spectra are the DA model atmospheres of \citet{Koester10}, at the distance and extinction of the primary.}
    \label{fig:sed}
\end{figure*}

We model the broadband photometry to characterize the primary. Since the joint orbit limits the companion to less than 1\% of the light in the $G$ band (Section~\ref{sec:orbit}), we fit the spectral energy distribution (SED) with a single-star model. We retrieve optical photometry from \Gaia{} DR4, the \Gaia{} synthetic photometry catalog \citep[GSPC,][]{GaiaCollaboration23_synthphot}, and SkyMapper DR4 \citep{Onken24}. We use infrared (IR) photometry from the Two Micron All Sky Survey \citep[2MASS,][]{Skrutskie06} and the Wide-field Infrared Survey Explorer \citep[WISE,][]{Wright10}. We do not include the Galaxy Evolution Explorer \citep[GALEX,][]{Bianchi17} near-ultraviolet (NUV) magnitude, $\rm{NUV} = 16.85 \pm 0.04$~mag, in the fit because the white dwarf could contribute flux in the ultraviolet (UV). We compare the observed NUV magnitude to that predicted by the model fit to the optical and infrared below. We set an uncertainty floor on the photometry of $\sigma = 0.02$~mag. Table \ref{tab:sed_phot} reports the photometry used in the SED fit. 

We model the SED with empirically calibrated models from the BaSeL library \citep{Lejeune97, Lejeune98} included in \texttt{pystellibs}\footnote{\url{https://github.com/mfouesneau/pystellibs}}. We use \texttt{emcee} \citep{ForemanMackey13} to sample over the effective temperature ($T_{\rm{eff}}$), the luminosity ($\log L$), the surface gravity ($\log g$), and the distance ($d$). We use a Gaussian prior on the surface gravity, $\mathcal{N}(4.45, 0.1)$, from the XGBoost catalog of \citet{Andrae23}, which is based on the \Gaia{} XP spectra and CatWISE photometry, because the photometry only weakly constrains the surface gravity. We use uniform priors on the effective temperature and the luminosity. We also fix the metallicity at the XGBoost value of $\rm{[M/H]} = +0.28$ and use $A_V = 0.071$~mag based on the three-dimensional dust map of \citet{Vergely22}. Finally, we use a prior on the distance from the posterior on the parallax in Section~\ref{sec:orbit}, $d = 123.71 \pm 0.11$~pc. We run 12 walkers for 4{,}000 steps and discard the first 1{,}000 as burn-in.

The left panel of Figure \ref{fig:sed} shows the SED fit, which has $\chi^2 = 22.8$ for the 17 magnitudes. We find $T_{\rm{eff}} = 5581 \pm 10$~K, $L = 0.723 \pm 0.004~L_\odot$, and $R_1 = 0.909 \pm 0.004~R_\odot$, where the uncertainties are statistical and do not include the uncertainty in the underlying model atmosphere.

We also show the \Gaia{} DR4 XP spectrum in the left panel of Figure \ref{fig:sed}. Although it is not included in the fit, it is in good agreement with the model. The IR residuals are all positive, with values of 0.02--0.05~mag for 2MASS and 0.01~mag for WISE, so the star is slightly fainter than the model in the IR. A cool main-sequence companion would instead add IR flux, so this is unlikely to be evidence of a luminous companion. 

% TODO: cite ebrelations
We estimate the mass of the primary using empirical relations calibrated on detached eclipsing binaries, which predict the mass from the effective temperature, metallicity, and surface gravity \citep{Rowan26}. We use the effective temperature from the SED fit and the XGBoost metallicity and surface gravity, with uncertainties of 0.1~dex on the latter two, and find $M_1 = 1.06 \pm 0.06~M_\odot$. Combined with the mass function and inclination from Section~\ref{sec:orbit}, this gives a companion mass of $M_2 = 0.636 \pm 0.023~M_\odot$. Since a $0.64~M_\odot$ main-sequence star would contribute far more than 1\% of the $G$-band light, the companion must be a WD.

A hot WD would be brighter than the primary in the UV. The SED model of the primary predicts $\rm{NUV} = 16.73$~mag, which is 0.12~mag brighter than the observed magnitude, so the NUV detection does not require a second source of light. There is no far-ultraviolet (FUV) detection. We estimate an upper limit of $\rm{FUV} > 20.9$~mag, scaled from the $5\sigma$ depth of the All-sky Imaging Survey \citep[19.9~mag in 100~s,][]{Morrissey07} to the exposure time (283~s). 

We use WD cooling models from \citet{Bedard20} included in \texttt{WDPhotTools} \citep{Lam22} to determine the effective temperature, surface gravity, and luminosity as a function of cooling age. We use DA model atmospheres from \citet{Koester10} to simulate the WD SED at the distance and extinction of the binary. Figure \ref{fig:sed} shows the WD models at cooling ages from 10~Myr to 3~Gyr with the photometry and the SED model of the primary. WDs with cooling ages of 0.1 and 0.2~Gyr ($T_{\rm{eff}} = 18{,}400$ and $15{,}300$~K) would have $\rm{FUV} = 15.9$ and $16.8$~mag, respectively, and are ruled out. The FUV limit requires $T_{\rm{eff}} < 10{,}300$~K, which corresponds to a cooling age $> 0.67$~Gyr. At this limit, the WD has $\rm{NUV} = 18.6$~mag and makes the system 0.17~mag brighter in the NUV than the primary alone. For cooling ages $> 2$~Gyr ($T_{\rm{eff}} < 6900$~K), the WD changes the NUV magnitude by $< 0.01$~mag. The UV photometry is therefore consistent with a WD companion that has cooled for more than $\sim$0.7~Gyr.

\begin{deluxetable}{llcc}
\tablecaption{Photometry of TIC~272090787 used in the SED fit, in order of wavelength. The uncertainties are the catalog values, and we apply an uncertainty floor of 0.02~mag in the fit. The GALEX NUV magnitude, below the line, is not used in the single-star fit. \label{tab:sed_phot}}
\tablehead{\colhead{Catalog} & \colhead{Filter} & \colhead{Magnitude} & \colhead{System}}
\startdata
SkyMapper DR4 & $u$ & $12.666 \pm 0.014$ & AB \\
SkyMapper DR4 & $v$ & $12.342 \pm 0.010$ & AB \\
SkyMapper DR4 & $g$ & $10.860 \pm 0.012$ & AB \\
Gaia DR4 & $G_{\rm BP}$ & $10.9108 \pm 0.0012$ & Vega \\
GSPC DR3 & F606W & $10.5094 \pm 0.0017$ & Vega \\
SkyMapper DR4 & $r$ & $10.494 \pm 0.009$ & AB \\
Gaia DR4 & $G$ & $10.5405 \pm 0.0004$ & Vega \\
SkyMapper DR4 & $i$ & $10.343 \pm 0.009$ & AB \\
Gaia DR4 & $G_{\rm RP}$ & $9.9961 \pm 0.0009$ & Vega \\
GSPC DR3 & F814W & $9.9244 \pm 0.0016$ & Vega \\
SkyMapper DR4 & $z$ & $10.300 \pm 0.012$ & AB \\
2MASS & $J$ & $9.467 \pm 0.024$ & Vega \\
2MASS & $H$ & $9.074 \pm 0.022$ & Vega \\
2MASS & $K_s$ & $8.999 \pm 0.019$ & Vega \\
AllWISE & $W1$ & $8.948 \pm 0.022$ & Vega \\
AllWISE & $W2$ & $9.002 \pm 0.019$ & Vega \\
AllWISE & $W3$ & $8.940 \pm 0.024$ & Vega \\
\hline
GALEX & NUV & $16.854 \pm 0.035$ & AB \\
\enddata
\end{deluxetable}

\section{Pulse Detection and Characterization} \label{sec:lightcurve}

The binary orbit and SED suggest that TIC~272090787 is a star+WD binary. Here we model the self-lensing signal identified in \S\ref{sec:target_selection} in more detail and see if it is consistent with the binary masses and inclination. 

\TESS{} observed TIC~272090787 in 22 sectors with TESS-SPOC (sectors 3--67) and 27 sectors with QLP (sectors 4--97). Unlike the astrometric-only orbit used in the search, the joint RV+astrometric orbit determines $\omega$ uniquely since the radial velocities measure the motion of the photometric primary. We therefore can predict the times of the lensing conjunction where the white dwarf is in front of the star. Using the joint RV+astrometric orbit fit, we predict that 12 sectors contain a lensing conjunction. In sector 3, the TESS-SPOC light curve ends $\sim 3$~days before the conjunction, and there is no QLP light curve for this sector. In sector 88, conjunction is predicted to fall $\sim 0.3$~days before the end of the \TESS{} light curve, limiting our ability to detrend the window around the pulse (though the pulse is partially visible). We therefore exclude these two sectors, leaving ten conjunctions. Eight have TESS-SPOC light curves, and all ten have QLP light curves. 

%Since the PDCSAP flux of TESS-SPOC is already corrected for crowding and the QLP aperture flux is not, we correct the detrended QLP flux $f$ as $1 + (f - 1)/c$, where $c$ is the fraction of the flux in the aperture that comes from the target.

\begin{figure*}[t!]
    \centering
    \includegraphics[width=\linewidth]{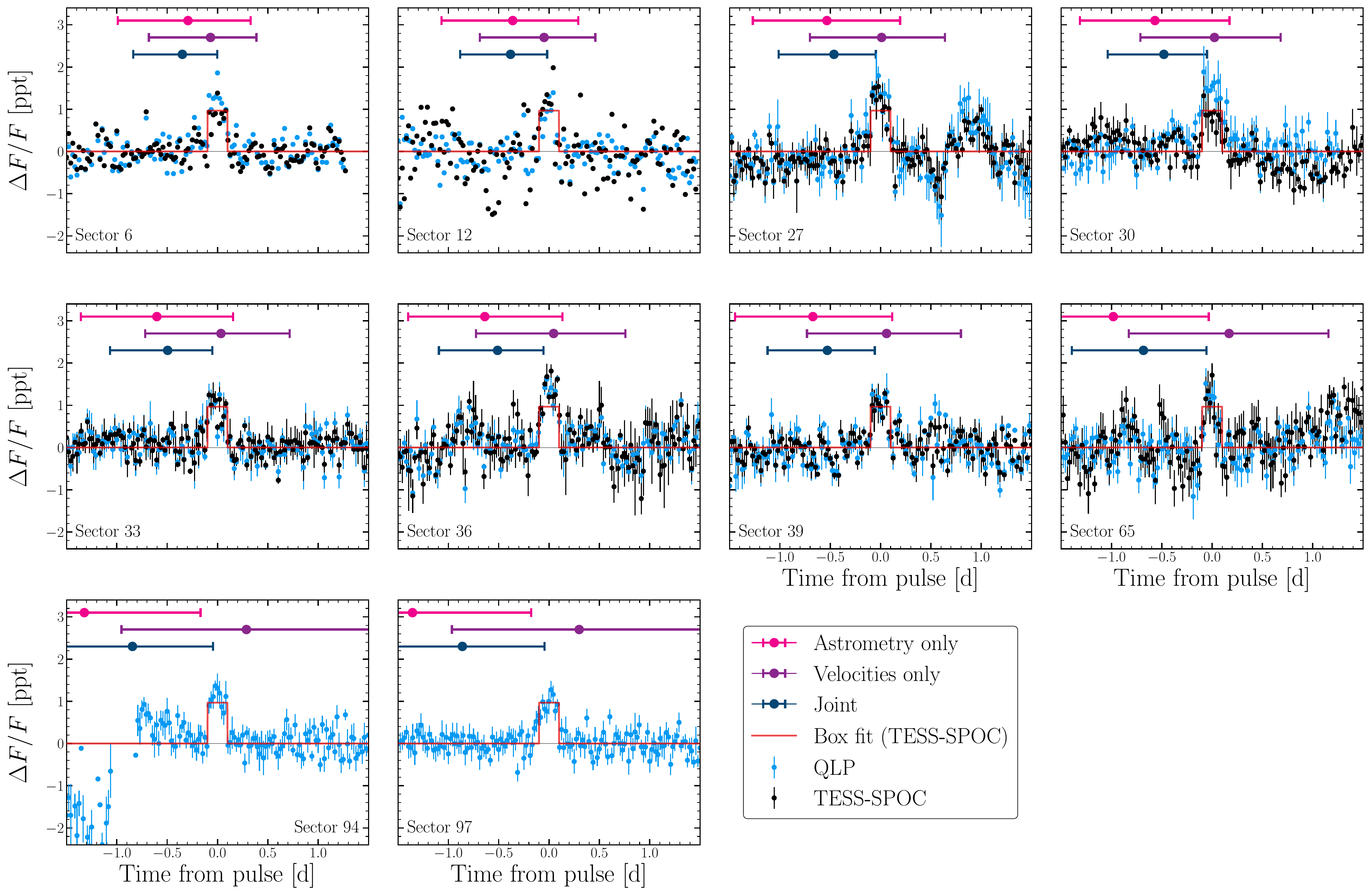}
    \caption{The ten lensing conjunctions of TIC~272090787 observed by \TESS{}, in TESS-SPOC (black) and QLP (blue), detrended and binned to 30~min, against the time from the fitted pulse ephemeris. The red line is the box fit to TESS-SPOC. The points at the top of each panel are the conjunction times predicted by the orbit fits to the astrometry alone (pink), the radial velocities alone (purple), and both together (dark blue). Each point is the median of the posterior samples, and its bar contains 95\% of them.}
    \label{fig:ephemeris}
\end{figure*}

We detrend each sector with {\tt wotan} \citep{Hippke19}, using a locally weighted linear regression with a 1.5~d window and fitting separately on either side of any gap longer than 0.5~d. We mask the flux within 0.2~d of each pulse. We first model the pulses as a box of width $w$ and height $h$ centered on
\begin{equation}
    t_N = t_{16} + (N - 16)\,P,
\end{equation}
\noindent where $N$ is the orbital cycle. We use the conjunction in sector 36, which is 16 orbital cycles from the \Gaia{} reference epoch, as the reference here because it is near the middle of the observed conjunctions. We then fit for $t_{16}$, $P$, $w$, and $h$ to the detrended flux within 0.75~d of all pulses at once, weighting each point by the robust scatter of its sector. With TESS-SPOC we find $t_{16} = \mathrm{BJD_{TDB}}\ 2459284.7913 \pm 0.0014$ and $P = 79.6032 \pm 0.0005$~d. QLP gives the same $t_{16}$ to within 0.0001~d and $P = 79.6030 \pm 0.0001$~d. The width is $w = 4.74 \pm 0.05$~hr.

This ephemeris is independent of the ephemeris predicted by the astrometric and spectroscopic orbit fits (\S\ref{sec:orbit}). For all three orbit models in Table \ref{tab:orbit}, we compare the predicted lensing conjunction time to the observed pulses in Figure \ref{fig:ephemeris}. Interestingly, the orbit model that uses just the radial velocities gives the best agreement with the timing of the self-lensing pulses, though the joint model is also in agreement at the $\sim 2\sigma$ level. Critically, we find a pulse at every predicted conjunction that occurs where \TESS{} data is available. In addition to the SPOC and QLP pipelines, we also use the TGLC \citep{Han23} and {\tt unpopular} \citep{Hattori22} light curves. We observe the pulses in all four \TESS{} pipelines. 

\begin{figure*}[t!]
    \centering
    \includegraphics[width=\linewidth]{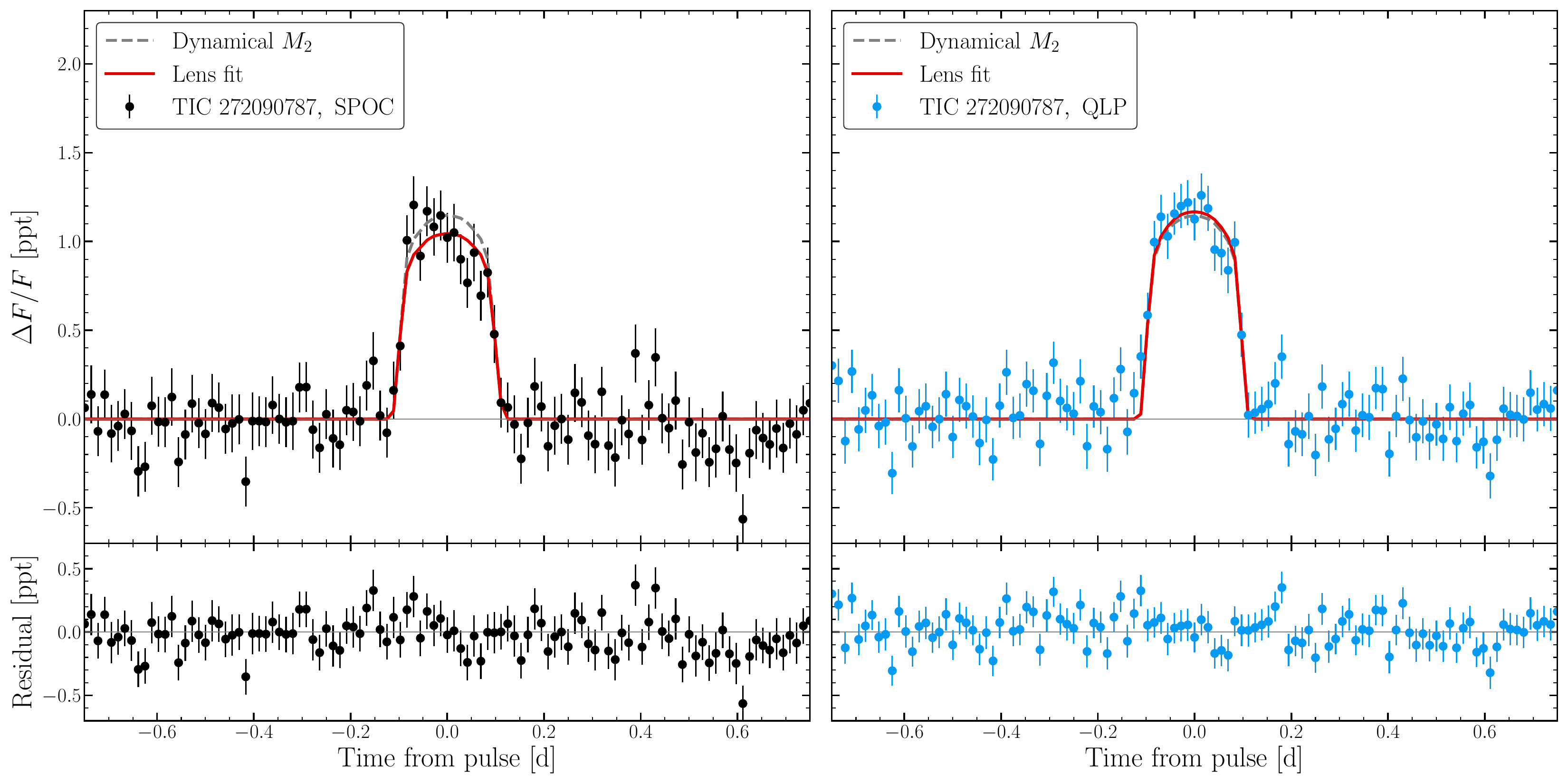}
    \caption{Stacked pulses of TIC~272090787 from TESS-SPOC (left, eight conjunctions) and QLP (right, ten conjunctions), in 20~min bins. The red line is the self-lensing model fit to the unbinned points of that pipeline. The dashed gray line is the same model with the dynamical mass, $M_2 = 0.636~M_\odot$, in place of the fitted mass. Both models are evaluated at the time of each point, averaged over its exposure, and binned in the same way as the data. The bottom panels show the stacked flux minus the fitted model.}
    \label{fig:lens_fit}
\end{figure*}

We use the ephemeris from the light curve fit to stack and bin the pulses into 20~min bins. The flux of a bin is the inverse-variance weighted mean of its points, where the uncertainty of a point is the robust scatter of its sector, and the uncertainty of the bin is that of the weighted mean. The weights are needed because the cadence of the \TESS{} full-frame images changed from 30~min to 10~min to 200~s, so the scatter of a single point differs between sectors. Figure \ref{fig:lens_fit} shows the stacked light curves from the TESS-SPOC and QLP pipelines. We see a similar signal in both pipelines with the expected inverse-transit shape from self-lensing. We also see the same signal in the TGLC and {\tt unpopular} stacked light curves. 

We model the pulses following the model of \citet{Kawahara18} applied to \textit{Kepler} self-lensing binaries \citep[see also][]{Kruse14, Masuda19b}. The Einstein radius of the WD is
\begin{equation}
    R_{\rm E} = \sqrt{\frac{4 G M_{\rm{WD}} a}{c^2}},
    \label{eq:einstein_radius}
\end{equation}
\noindent where $a$ is the semi-major axis from Kepler's third law. The orbit and the SED give $R_{\rm E} = 0.0224 \pm 0.0006~R_\odot$. For comparison, using the zero-temperature mass--radius relation of Eggleton \citep[as given by][]{Verbunt88}, we find $R_{\rm{WD}} = 0.0119 \pm 0.0003~R_\odot$ using the dynamical mass from \S\ref{sec:sed}. Pulses are not observable unless $\sqrt{2} R_{\rm E} > R_{\rm{WD}}$, which is satisfied here.

The light curve is a combination of a brightening from the lensing, $f_{\rm pulse}$, and a dimming from the eclipse of the star by the WD, $f_{\rm eclipse}$ \citep[Equation 3 of][]{Kawahara18}:
\begin{equation}
    \frac{\Delta F}{F} = f_{\rm pulse} - f_{\rm eclipse}.
    \label{eq:lens_model}
\end{equation}
\noindent We model the eclipse term as a simple transiting body of radius $R_{\rm{WD}}$. For the pulse term, when $R_{\rm E} \ll R_1$ the lens adds the light of an area $2\pi R_{\rm E}^2$ of the stellar surface behind it \citep{Agol03}. Following \citet{Kawahara18}, we therefore use  the inverse of a light curve of a transiting body of radius $R_{\rm E}$ with its depth doubled. This approximation is valid when $R_{\rm E} \ll R_1$ and $R_{\rm E}$ is not too different from $R_{\rm{WD}}$. Here $R_{\rm E}/R_1 = 0.025$ and $R_{\rm E}/R_{\rm{WD}} = 1.9$.

We compute both transit light curves with the quadratic limb-darkening model of \citet{Mandel02}, as implemented in {\tt exoplanet-core} \citep{Agol20, ForemanMackey21}. They depend on time through the projected distance between the WD and the center of the star, in units of $R_1$. We assume $e\approx 0$, so that for the pulse of cycle $N$
\begin{equation}
    z = \sqrt{b^2 + \left[\frac{2\pi a}{R_1}\frac{t - t_N}{P}\right]^2},
    \label{eq:z}
\end{equation}
\noindent where $b = a\cos i/R_1$ is the impact parameter. In the fit we compute $R_{\rm{WD}}$ from $M_{\rm{WD}}$ with the same mass--radius relation, and we neglect the light of the WD. We fix the limb-darkening coefficients at $u_1 = 0.348$ and $u_2 = 0.256$, interpolated from the \TESS{}-band tables of \citet{Claret17} at $T_{\rm{eff}} = 5581$~K, $\rm{[M/H]} = +0.28$, and the surface gravity implied by $M_1$ and $R_1$, $\log g = 4.55$.

The SED and orbit offer an independent estimate of the pulse height. Averaged over the stellar disk, lensing adds $2(R_{\rm E}/R_1)^2 = 1.22 \pm 0.06$~ppt and the eclipse by the WD removes $(R_{\rm{WD}}/R_1)^2 = 0.17$~ppt, for a net pulse of $1.04 \pm 0.07$~ppt. A lens that crosses the center of the star would take $P R_1/(\pi a) = 5.95 \pm 0.10$~hr to do so. The astrometric inclination allows any impact parameter on the disk, so it does not predict the duration. The observed pulse is shorter than a central crossing, so the WD must cross the star off center.

\begin{figure*}[t!]
    \centering
    \includegraphics[width=\linewidth]{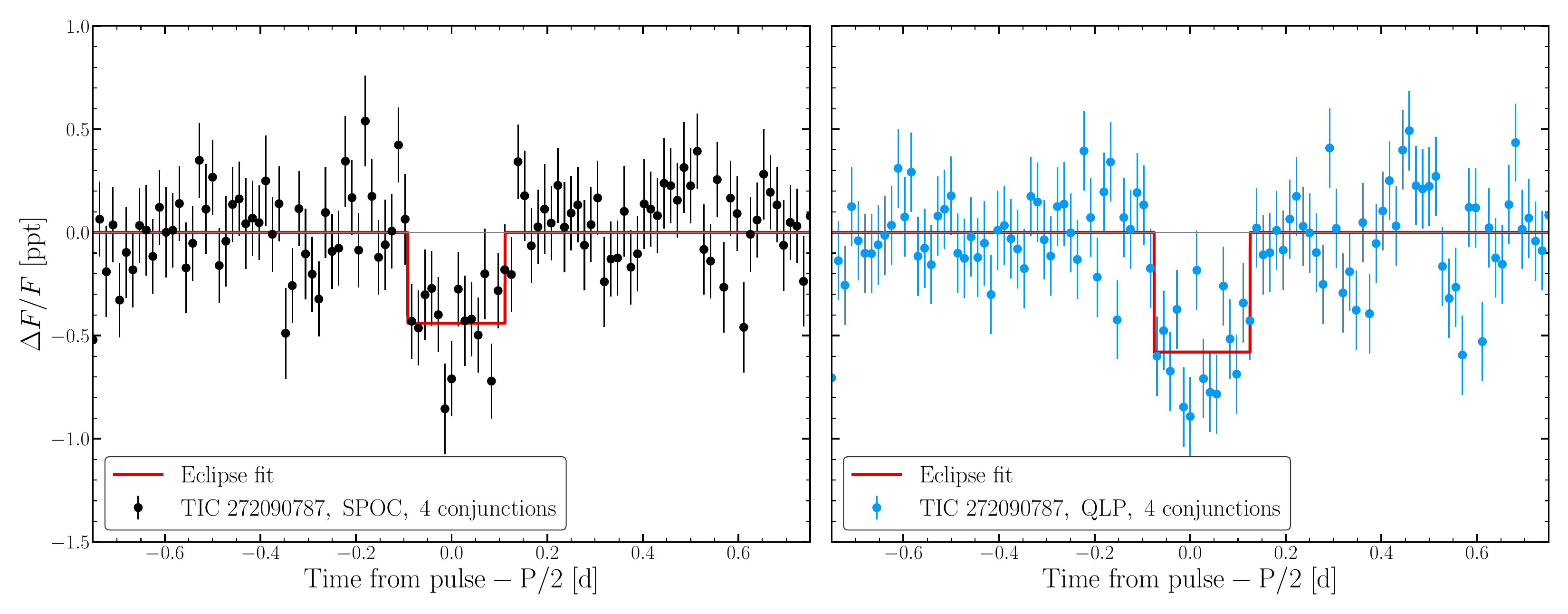}
    \caption{Stacked eclipses of the WD in TIC~272090787 from TESS-SPOC (left, four conjunctions) and QLP (right, four conjunctions), in 20~min bins, against the time from half a period before the pulse ephemeris. The red line is the box fit to the unbinned points of that pipeline, with its duration fixed at the crossing time from the lens model.}
    \label{fig:eclipse}
\end{figure*}

We fit Equation~\ref{eq:lens_model} to the detrended, unbinned points within 0.75~d of the pulses, solving for $t_{16}$, $P$, $M_{\rm{WD}}$, and $b$. We fix $M_1$ and $R_1$ at the values from Section~\ref{sec:sed}. We use Nelder--Mead for optimization \citep{Nelder65}, and determine uncertainties by bootstrapping over the conjunctions. We repeat this for the four \TESS{} light curve pipelines. 

With TESS-SPOC we find $M_{\rm{WD}} = 0.60^{+0.03}_{-0.02}~M_\odot$ and $b = 0.58^{+0.03}_{-0.01}$, and with QLP we find $M_{\rm{WD}} = 0.64^{+0.02}_{-0.03}~M_\odot$ and $b = 0.59^{+0.02}_{-0.07}$. The TGLC and {\tt unpopular} light curves give $M_{\rm{WD}} = 0.67$ and $0.66~M_\odot$, with $b = 0.54$ and $0.58$. The $\chi^2$ per point is between 0.81 and 0.97 for the four pipelines. Figure~\ref{fig:lens_fit} compares the model with the stacked pulses.

The mass from the height of the pulse agrees with the dynamical mass, $M_2 = 0.636 \pm 0.023~M_\odot$ (Section~\ref{sec:sed}). The ratio of the two is $0.94^{+0.07}_{-0.05}$ for TESS-SPOC and $1.01^{+0.05}_{-0.07}$ for QLP, and it is 1.06 and 1.04 for TGLC and {\tt unpopular}. The masses from the four pipelines differ by up to $0.07~M_\odot$, which is more than the bootstrap uncertainty of any one of them, so the choice of light curve is the larger source of uncertainty on the lens mass. The impact parameter corresponds to an orbit that is $0.33^\circ$ from edge-on, consistent with the astrometric inclination in Table~\ref{tab:orbit}.

We also observe eclipses when the WD passes behind the star. Four eclipsing conjunctions have TESS-SPOC light curves (sectors 11, 34, 37, and 66), and four have QLP light curves (sectors 34, 37, 66, and 90). We use the same detrending as for the pulses and fit a box of depth $\delta$ centered on $t_N - P/2 + \Delta t$, where $t_N$ and $P$ are fixed from the self-lensing model.

Figure~\ref{fig:eclipse} shows the stacked light curves. We find $\delta = 0.44^{+0.12}_{-0.11}$~ppt and $\Delta t = +0.010^{+0.015}_{-0.005}$~d with TESS-SPOC, and $\delta = 0.58 \pm 0.08$~ppt and $\Delta t = +0.025^{+0.005}_{-0.010}$~d with QLP. The TGLC and {\tt unpopular} light curves give $\delta = 0.58^{+0.09}_{-0.11}$ and $0.82^{+0.35}_{-0.30}$~ppt from three and six conjunctions. Given the lower signal amplitude and smaller number of conjunctions for the eclipses than for the pulses, the depth has a larger uncertainty and is more pipeline-dependent. 

The depth of the total eclipse constrains the surface brightness ratio of the binary. We compute $\delta$ as a function of the WD temperature with the same models as in Section~\ref{sec:sed}: the cooling models of \citet{Bedard20} at the dynamical mass give the radius of the WD, $R_{\rm{WD}} = 0.0123~R_\odot$ at these temperatures, the DA model atmospheres of \citet{Koester10} give its flux in the \TESS{} band, and the SED model gives that of the primary. The depths correspond to $T_{\rm{eff}} = 7700 \pm 700$~K for TESS-SPOC and $8500^{+400}_{-500}$~K for QLP. Both are below the limit of $10{,}300$~K from the FUV non-detection, and a WD this cool would make the system only 0.02--0.05~mag brighter in the NUV, which is smaller than the difference between the observed NUV magnitude and the SED model. 

%The WD contributes only $\sim$0.05\% of the light in the \TESS{} band, so neglecting it in the lens model has no effect on the pulse height. 

\section{Conclusions} \label{sec:conclusions}

Blind searches for self-lensing signals in \TESS{} photometry are challenging due to false positives from stellar variability, instrumental systematics, and asteroid crossing events \citep[e.g.,][]{Yamaguchi24d}. Here we use astrometric orbits to narrow the search volume considerably. We select edge-on orbits (Figure \ref{fig:inclination}) and search for pulses at the conjunction times (Figure \ref{fig:contrast}). After visual inspection, we identify one strong self-lensing binary, TIC~272090787.

We jointly model the \Gaia{} epoch astrometry and the \Gaia{} RVs to characterize the orbit, which has a period of $P = 79.587 \pm 0.010$~d and is near-circular (Figure \ref{fig:orbit}). The joint model also gives a posterior on the flux ratio for an assumed photometric primary mass (Figure \ref{fig:orbit_corner}). We find that the companion is consistent with being dark ($< 1\%$ of the $G$-band light) for any reasonable range of primary mass. 

We fit the SED from broadband photometry as a single star and find that the primary is consistent with a G dwarf with $R_1 = 0.909 \pm 0.004~R_\odot$ (Figure~\ref{fig:sed}). Using empirical relations calibrated on eclipsing binaries, we estimate $M_1 = 1.06 \pm 0.06~M_\odot$, so the companion mass is $M_2 = 0.636 \pm 0.023~M_\odot$. A main-sequence star of this mass is ruled out by the limit on the flux ratio, so the companion must be a WD. There is no evidence for the WD in the ultraviolet photometry, which requires $T_{\rm{eff}} < 10{,}300$~K.

\TESS{} observed ten lensing conjunctions of this binary, and we find the pulse in all ten cases (Figure~\ref{fig:ephemeris}). We find that the signal is consistent across different light curve pipelines. We model the pulses to improve the period, $P = 79.6032 \pm 0.0005$~d, which is more precise than the period from the \Gaia{} astrometry and RVs. We fit a self-lensing model to the pulses and find a WD mass of $0.60$--$0.67~M_\odot$, depending on the light curve used (Figure~\ref{fig:lens_fit}). This mass depends only on the height of the pulse and the properties of the primary, and we find that it agrees with the dynamical mass. 

We also detect the eclipse of the WD when it passes behind the primary (Figure~\ref{fig:eclipse}). The eclipse is shallower than the pulse and is observed in fewer conjunctions, so the depth is more uncertain and depends on the light curve used. We find $\delta = 0.44^{+0.12}_{-0.11}$~ppt with TESS-SPOC and $\delta = 0.58 \pm 0.08$~ppt with QLP. These depths correspond to WD temperatures of $T_{\rm{eff}} = 7700 \pm 700$~K and $8500^{+400}_{-500}$~K, consistent with the upper limit from the ultraviolet photometry.

While this paper was in preparation, \citet{Kawahara26} independently reported TIC~272090787 as a self-lensing binary. They also start from the \Gaia{} DR4 astrometric orbits, but use a different selection. They search the \TESS{} light curves of 14,344 binaries with $G < 13$~mag and inclinations within $10^\circ$--$20^\circ$ of edge-on, whereas we require the inclination to be consistent with edge-on at $2\sigma$ and at least ten \TESS{} sectors with a predicted conjunction. They then fit the pulses, the RVs, and the astrometry simultaneously, with priors on the mass, radius, and temperature of the primary from the \Gaia{} DR4 astrophysical parameters. We instead fit the orbit, the SED, and the pulses separately, so that the mass from the lens model can be compared to the dynamical mass.

Despite these differences in approach, we find consistent characterization of the binary. \citet{Kawahara26} report $P = 79.60311 \pm 0.00011$~d, $K_1 = 22.03 \pm 0.12~\rm{km\,s^{-1}}$, a pulse height of $1030 \pm 74$~ppm, and an orbit that is $0.36 \pm 0.04^\circ$ from edge-on, compared to our $P = 79.6032 \pm 0.0005$~d, $K_1 = 22.10 \pm 0.21~\rm{km\,s^{-1}}$, $\sim$1~ppt, and $0.33^\circ$. 

Their WD mass, $M_2 = 0.637^{+0.047}_{-0.046}~M_\odot$, agrees with ours. Their primary mass, $M_1 = 1.08 \pm 0.14~M_\odot$, and radius, $R_1 = 0.94^{+0.06}_{-0.07}~R_\odot$, are also consistent with ours, and the smaller uncertainties we find come from the SED fit and the empirical mass relations. \citet{Kawahara26} also report a secondary eclipse of the WD with a depth of $507 \pm 70$~ppm, which gives a WD temperature of $8700^{+1100}_{-900}$~K. This is consistent with the depths we find, $\delta = 0.44^{+0.12}_{-0.11}$~ppt (TESS-SPOC) and $0.58 \pm 0.08$~ppt (QLP), and with the WD temperatures of $7700 \pm 700$~K and $8500^{+400}_{-500}$~K.

\citet{Kawahara26} also report a second self-lensing binary, TIC~382044802 (\Gaia{} DR4 4763604543604790272), with a 21.7~d period, a $1.04~M_\odot$ WD, and a pulse height of $302 \pm 18$~ppm. This is the second candidate we identify in \S\ref{sec:target_selection}. Unlike for TIC~272090787, we did not see a consistent brightening in every conjunction, leading us to not consider it here. We do, however, recover the self-lensing signal when the individual lensing conjunctions are stacked and summed.

TIC~272090787 is similar to the \textit{Kepler} self-lensing binary KOI-3278, which is a G dwarf with a $0.5$--$0.6~M_\odot$ WD in an 88~d orbit \citep{Kruse14, Yahalomi19}. In both cases the orbit is much smaller than the radius the WD progenitor would have reached on the asymptotic giant branch, so the binary must have gone through a phase of mass transfer. Unlike the \textit{Kepler} binaries, TIC~272090787 is bright ($G = 10.5$~mag) and has an astrometric orbit, making it one of the few WD+MS binaries where the WD mass can be measured both dynamically and from self-lensing. Ultraviolet spectroscopy could be used to detect the WD directly and provide an independent measurement of its temperature. 

We can expect the number of self-lensing binaries to increase with the Nancy Grace Roman Space Telescope, which will monitor more than 100~million stars in the Galactic bulge with a 15~min cadence. \citet{Gandhi23} predict that this will be sensitive to self-lensing binaries, and neutron star and black hole lenses may be discoverable. However, as with \TESS{}, blind photometric searches will be challenging. Most self-lensing binaries will only show one or two pulses per season. Binary astrometric orbits from \textit{Roman} \citep[e.g.,][]{Lam26} may provide a similar pathway for selecting edge-on binaries and identifying pulses at conjunction times. 

%% Please use the acknowledgment and contribution environments. This will 
%% be anonomyized when the "anonymous" style option is used. 
\begin{acknowledgments}

We thank Kareem El-Badry for sharing an early version of the reprocessed \Gaia{} astrometric catalog. We thank Natasha Abrams and Eric Bellm for helpful discussions. This project was developed as part of the 2026 \Gaia{} Relay in Santa Barbara, hosted by the Kavli Institute for Theoretical Physics (KITP). This research was supported in part by grant NSF PHY-2309135 to KITP. We thank the organizers and participants of the Pasadena \Gaia{} DR4 hackathon, hosted at the Carnegie Observatories, for exciting discussions and collaboration. DMR is supported by NASA Hubble Fellowship grant HST-HF2-51588.001-A awarded by the Space Telescope Science Institute, which is operated by the Association of Universities for Research in Astronomy, Inc., for NASA, under contract NAS5-26555.

This work has made use of data from the European Space Agency (ESA) mission
{\it Gaia} (\url{https://www.cosmos.esa.int/gaia}), processed by the {\it Gaia} Data Processing and Analysis Consortium (DPAC, \url{https://www.cosmos.esa.int/web/gaia/dpac/consortium}). Funding for the DPAC has been provided by national institutions, in particular the institutions participating in the {\it Gaia} Multilateral Agreement.

This paper includes data collected with the TESS mission, obtained from the MAST data archive at the Space Telescope Science Institute (STScI). Funding for US Institutions for the TESS mission is provided by the NASA Explorer Program. STScI is operated by the Association of Universities for Research in Astronomy, Inc., under NASA contract NAS5-26555.

This work has benefited from using Claude Code for code development and text editing.

\end{acknowledgments}

\bibliography{main}{}
\bibliographystyle{aasjournalv7}



\end{document}